\documentclass[aps,prl,twocolumn,floatfix,nofootinbib,showpacs,superscriptaddress,preprintnumbers]{revtex4-1}

\usepackage{latexsym}
\usepackage{amsmath}
\usepackage{amssymb}
\usepackage{amsfonts}

\usepackage[mathscr,scaled=1.15]{urwchancal}
\DeclareFontFamily{OT1}{pzc}{}
\DeclareFontShape{OT1}{pzc}{m}{it}%
{<-> s * [1.15] pzcmi7t}{}
\DeclareMathAlphabet{\mathpzc}{OT1}{pzc}{m}{it}

\usepackage{CJKutf8}
\usepackage{color}
\usepackage{slashed}
\usepackage{dsfont}

\usepackage{supertabular}
\usepackage{placeins}
\usepackage{epsfig}
\usepackage{graphicx}

\usepackage{capt-of}

\usepackage{newtxtext}
\usepackage[noamssymbols]{newtxmath}

\usepackage{mathrsfs}

\usepackage{bm}

\definecolor{purple}{rgb}{0.5,0,0.5}
\definecolor{blue}{rgb}{0.0,0,0.9}
\usepackage[colorlinks=true, pdfstartview={FitV null}, linkcolor=blue, citecolor=blue, urlcolor=blue]{hyperref}

\newcounter{suppsec}

\begin{document}

\preprint{USTC-ICTS/PCFT-26-106}

\title{Baryons of Arbitrary Spin: Covariant Three-Quark Amplitudes and Partial Waves}

\author{Chen Chen}
%\email[]{chenchen1031@ustc.edu.cn}
\affiliation{Interdisciplinary Center for Theoretical Study, University of Science and Technology of China, Hefei, Anhui 230026, China}
\affiliation{Peng Huanwu Center for Fundamental Theory, Hefei, Anhui 230026, China}

\date{January 4, 2027}

\begin{abstract}
We construct two complete orthonormal bases for three-quark Faddeev amplitudes of arbitrary spin $J=n+1/2$.
For noncollinear relative three-momenta, we obtain all $64(n+1)$ Dirac--Lorentz covariants in closed form from a single Gram matrix.
For collinear momenta, the number of independent covariants falls to 24 for $J=1/2$ and saturates at 32 for all $J\geq3/2$.
Irreducible spherical tensors yield a rest-frame partial-wave basis of definite total quark spin and orbital angular momentum.
The projection of orbital angular momentum onto the normal to the momentum plane governs baryon parity.
\end{abstract}

\maketitle

%%%%%%%%%%%%%%%%%%%%%%%%%%%%%%%%%%%%%%%%%%%%%%%%%%%%%%%%%%%%%%%%%%%%%%%%%%%%%%
%%%%%%%%%%%%%%%%%%%%%%%%%%%%%%%%%%%%%%%%%%%%%%%%%%%%%%%%%%%%%%%%%%%%%%%%%%%%%%

\textit{Introduction}---Quantum chromodynamics (QCD) describes the strong interaction in terms of quarks and gluons. At short distances, asymptotic freedom permits a perturbative description of their interactions. At hadronic scales, these same degrees of freedom are confined, and their dynamics generates a nonzero nucleon mass even in the light-quark chiral limit. The spectrum of nucleon excitations tests how this dynamics organizes states of different spins and parities, while electromagnetic transitions from the ground state probe their internal structure.

Disentangling resonances that overlap in mass requires complementary experimental probes. Polarization measurements in pion and $\eta$ photoproduction at ELSA and MAMI and in kaon--hyperon photoproduction at SPring-8 constrain different combinations of the underlying reaction amplitudes\,\cite{Burkert:2025coj,LEPS:2005hji}.
Charmonium decays provide an independent avenue to the nucleon spectrum: an analysis of $\psi(3686)\to p\bar p\pi^0$ at BESIII identified two nucleon excitations above $2\,\mathrm{GeV}$, including a state with $J^P=5/2^-$\,\cite{BESIII:2012ssm}.

At Jefferson Lab, the $N^\ast$ program connects spectroscopy with structure by extracting the helicity amplitudes for $\gamma^\ast p\to N^\ast$ from exclusive meson electroproduction over a range of photon virtualities $Q^2$\,\cite{Achenbach:2025kfx}.
Independent analyses of single- and double-pion electroproduction with CLAS yield consistent electrocouplings for each of two nearly degenerate resonances of opposite parity, $N(1675)\,5/2^-$ and $N(1680)\,5/2^+$\,\cite{CLAS:2014fml,Mokeev:2026plj}.
As CLAS12 extends these measurements to higher resonance masses and photon virtualities\,\cite{Achenbach:2025kfx}, a central challenge for theory is to account for both the excitation spectrum and the electromagnetic transition amplitudes with the same underlying dynamics.

Lattice QCD has resolved finite-volume levels in the nucleon channel for spins up to $J=7/2$\,\cite{Edwards:2011jj}.
Extracting resonance poles and electromagnetic transition amplitudes at physical quark masses remains challenging when several hadronic decay channels are open\,\cite{Burkert:2025coj}.
In continuum QCD, a baryon that couples to three quark fields appears as a pole in the three-quark scattering matrix, whose residue encodes the covariant Faddeev amplitude\,\cite{Cahill:1988dx,Reinhardt:1989rw,Efimov:1990uz,Eichmann:2009qa,Eichmann:2016yit,Barabanov:2020jvn}.
Although a prescription for generating higher-spin covariants from the spin-$\tfrac12$ basis is available\,\cite{Eichmann:2016yit,Sanchis-Alepuz:2017jjd}, two tasks remain at arbitrary spin: to construct a complete orthonormal basis in closed form and to resolve the amplitude into partial waves of definite total quark spin $s$ and orbital angular momentum $\ell$.

In this Letter, we address both tasks for baryons of arbitrary spin $J=n+1/2$.
For noncollinear relative three-momenta, the Gram--Schmidt construction of all $64(n+1)$ Dirac--Lorentz covariants requires only a single $(n+1)\times(n+1)$ Gram matrix.
The resulting closed-form basis permits direct projection of the Faddeev equation in any $J^P$ channel.
To construct the partial-wave basis, we couple three-quark spin kets to baryon spin bras to form irreducible spherical tensors whose rank coincides with the orbital angular momentum quantum number $\ell$.
The resulting partial-wave classification and parity selection rule are model independent, whereas the relative strengths of the partial waves are determined by the dynamics.

\medskip

%%%%%%%%%%%%%%%%%%%%%%%%%%%%%%%%%%%%%%%%%%%%%%%%%%%%%%%%%%%%%%%%%%%%%%%%%%%%%%
%%%%%%%%%%%%%%%%%%%%%%%%%%%%%%%%%%%%%%%%%%%%%%%%%%%%%%%%%%%%%%%%%%%%%%%%%%%%%%

\begin{figure}[t]
\centering
\includegraphics[clip,width=0.2\textwidth]{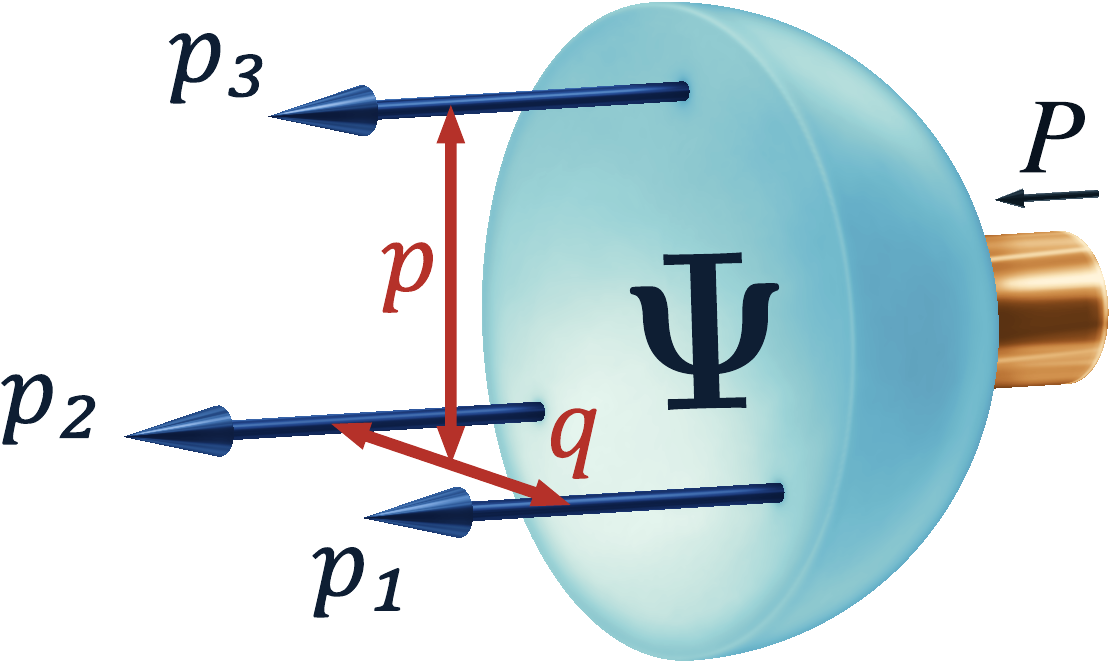}
\caption{Momentum routing for the three-quark Faddeev amplitude $\bm{\Psi}$ (\textit{teal hemisphere}). The \textit{thin blue arrows} and the \textit{thick gold cylinder} represent the three quark legs and the baryon leg, respectively. The total momentum is $P=p_1+p_2+p_3$, and the relative momenta are $p=(2p_3-p_1-p_2)/3$ and $q=(p_2-p_1)/2$.}
\label{fig:faddeevamp}
\end{figure}

\textit{Faddeev amplitude}---The Faddeev amplitude $\bm{\Psi}$ shown in Fig.\,\ref{fig:faddeevamp} satisfies a homogeneous, Poincar\'e-covariant three-body Faddeev equation (depicted in Fig.\,\ref{fig:faddeeveq} of the Supplemental Material). Its exact kernel comprises a three-quark irreducible contribution and three pairwise interactions, one for each choice of spectator quark\,\cite{Eichmann:2009qa,Eichmann:2016yit}.

The dressed-quark propagators and the interaction kernel entering the Faddeev equation are determined, in principle, by the Dyson--Schwinger equations (DSEs) of QCD, an exact hierarchy of coupled integral equations for the theory's Schwinger functions\,\cite{Roberts:1994dr,Roberts:2000aa,Eichmann:2016yit,Fischer:2018sdj,Roberts:2021nhw}.

Applications of the quark--diquark treatment of the Faddeev equation include calculations of the nucleon-to-Roper electromagnetic transition form factors\,\cite{Segovia:2015hra,Chen:2018nsg,Burkert:2017djo} and predictions for the corresponding $\gamma^\ast p\to\Delta^+(1600)$ form factors\,\cite{Lu:2019bjs}.
For the latter transition, a subsequent analysis of CLAS double-pion electroproduction data confirmed the predicted $Q^2$ dependence of all three electrocouplings\,\cite{Mokeev:2023zhq}. The same framework provides a unified description of the elastic and transition axial form factors of the nucleon and the $\Delta(1232)$\,\cite{Chen:2020wuq,Chen:2021guo,Chen:2022odn,Yin:2023kom,Chen:2023zhh}.
The nucleon gravitational form factors have also been calculated using a covariant three-quark Faddeev equation\,\cite{Yao:2024ixu}.

Irrespective of the interaction kernel, the three-quark amplitude admits the decomposition
\begin{align}
\label{faddeevamp}
\bm{\Psi}
=\sum_{\mathsf f}{}^{(\mathsf f)}\Psi
 \otimes{}^{(\mathsf f)}\mathsf F
 \otimes\varepsilon_{\mathfrak a\mathfrak b\mathfrak c}\,,
\end{align}
where $\mathsf f$ labels the independent flavor tensors ${}^{(\mathsf f)}\mathsf F$ and ${}^{(\mathsf f)}\Psi$ denotes the corresponding Dirac--momentum amplitude. The color singlet $\varepsilon_{\mathfrak a\mathfrak b\mathfrak c}$ is totally antisymmetric. Consequently, the Pauli principle requires the combined Dirac--momentum and flavor amplitude to be symmetric under permutations of the three quarks\,\cite{Eichmann:2011vu,Sanchis-Alepuz:2017jjd,Eichmann:2016yit}.

At fixed $J^P$, all flavor components can be expanded in the same Dirac--Lorentz basis. Higher-spin covariants are generated by adjoining symmetric momentum tensors to the spin-$\tfrac12$ basis and applying the appropriate Rarita--Schwinger projector\,\cite{Eichmann:2016yit,Sanchis-Alepuz:2017jjd}.
The resulting covariants are not mutually orthogonal. We show below that, for arbitrary $J=n+\tfrac12$, their orthonormalization requires only a single $(n+1)\times(n+1)$ Gram matrix.

\medskip

%%%%%%%%%%%%%%%%%%%%%%%%%%%%%%%%%%%%%%%%%%%%%%%%%%%%%%%%%%%%%%%%%%%%%%%%%%%%%%
%%%%%%%%%%%%%%%%%%%%%%%%%%%%%%%%%%%%%%%%%%%%%%%%%%%%%%%%%%%%%%%%%%%%%%%%%%%%%%

\textit{Covariant Dirac basis for arbitrary spin}---For a positive-energy baryon of spin $J=n+\tfrac12$ and definite parity, the Dirac--momentum amplitude multiplying each flavor tensor in Eq.\,\eqref{faddeevamp} admits an expansion in a complete basis of Dirac--Lorentz covariants $\mathsf{X}_i^{\{\mu_n\}}(p,q,P)$:
\begin{align}
{}^{(\mathsf f)}\Psi_{\alpha\beta\gamma\delta}^{\{\mu_n\}}(p,q,P)
 =
\sum_{i=1}^{N_{\rm D}^{J}}
{}^{(\mathsf f)}\mathfrak{s}_i(t)\,
\big[\mathsf{X}_i^{\{\mu_n\}}\big]_{\alpha\beta\gamma\delta}\,.
\label{diracamp}
\end{align}
Here $\alpha,\beta,\gamma$ are the quark Dirac indices, while $\delta$ and $\{\mu_n\}\equiv(\mu_1\ldots\mu_n)$ are the baryon Dirac and Lorentz indices, respectively. On the baryon mass shell, $P^2=-m_B^2$, the scalar dressing functions ${}^{(\mathsf f)}\mathfrak{s}_i$ depend on five independent invariants formed from the relative momenta $p,q$ and the total momentum $P$: $t:=\{p^2,q^2,p\cdot q,p\cdot P,q\cdot P\}$.
The basis contains $N_{\rm D}^{1/2}=64$ covariants for the nucleon and $N_{\rm D}^{3/2}=128$ for the $\Delta(1232)$\,\cite{Eichmann:2016yit,Eichmann:2009qa,Eichmann:2011vu,Sanchis-Alepuz:2011egq,Sanchis-Alepuz:2014sca,Qin:2018dqp,Qin:2019hgk}.

We construct the higher-spin bases from the positive-parity spin-$\tfrac12$ basis. On the mass shell, $\hat P=P/(i m_B)$ satisfies \mbox{$\hat P^2=1$}. For each relative momentum $k\in\{p,q\}$, we define the transverse momentum $k^\mu_T=(\delta^{\mu\nu}-\hat{P}^\mu\hat{P}^\nu)k^\nu$ and its unit vector $\widehat{k_T}^\mu = k_T^\mu/\sqrt{k_T^2}$.
For linearly independent $p_T^\mu$ and $q_T^\mu$, we define $y=\widehat{p_T}\cdot\widehat{q_T}$ and construct the orthonormal frame
\begin{subequations}
\label{orthonormalframe}
\begin{align}
n_4^\mu &= \hat P^\mu\,,
\\
n_3^\mu &= \widehat{p_T}^{\,\mu}\,,
\\
n_2^\mu &=
\frac{\widehat{q_T}^{\,\mu}-y\,n_3^\mu}{\sqrt{1-y^2}}\,,
\\
n_1^\mu &=
\varepsilon^{\mu\alpha\beta\gamma}
n_2^\alpha n_3^\beta n_4^\gamma\,,
\end{align}
\end{subequations}
with $\varepsilon^{1234}=+1$ and $n_i\cdot n_j=\delta_{ij}$.

In this frame, define the four Dirac matrices $(\mathfrak D_1,\mathfrak D_2,\mathfrak D_3,\mathfrak D_4):=(\mathds{1},\slashed n_2\slashed n_3\slashed n_4,\slashed n_2,\slashed n_3)$. For a spin-$\tfrac12$ baryon of positive parity and positive energy, the 64 basis covariants can be chosen as\,\cite{Eichmann:2009qa,Eichmann:2016yit}
\begin{align}
\label{basis0}
\mathsf X_{\kappa ij\sigma}
:=
(\gamma^5)^\kappa\mathfrak D_i\Lambda_\sigma(P)\gamma^5 C
\otimes
(\gamma^5)^\kappa\mathfrak D_j\Lambda_+(P)\,,
\end{align}
where $i,j=1,\ldots,4$, $\kappa=0,1$, and $\sigma=\pm1$. The energy projectors are $\Lambda_\sigma(P)=(\mathds{1}+\sigma\slashed{\hat P})/2$; the $\Lambda_+(P)$ on the far right projects the external baryon index onto its positive-energy subspace. We use $C=\gamma^4\gamma^2$ for the charge-conjugation matrix and the index convention $(A\otimes B)_{\alpha\beta\gamma\delta}=A_{\alpha\beta}B_{\gamma\delta}$.
Left multiplication of each covariant in Eq.\,\eqref{basis0} by either $\mathds{1}\otimes\gamma^5$ or $\gamma^5\otimes\mathds{1}$ yields a negative-parity basis.

For $J=n+\tfrac12$, we construct $n+1$ symmetric rank-$n$ momentum tensors from the transverse vectors $n_2$ and $n_3$:
\begin{align}
\label{momentumtensors}
\mathfrak N_r^{\{\mu_n\}}
:=
\mathsf{Sym}\big[
n_2^{\mu_1}\cdots n_2^{\mu_r}
n_3^{\mu_{r+1}}\cdots n_3^{\mu_n}
\big]\,,
\end{align}
where $r=0,\ldots,n$ counts the factors of $n_2$, and $\mathsf{Sym}$ averages over all $n!$ permutations of $\mu_1,\ldots,\mu_n$.
For $n=0$, the empty product gives $\mathfrak N_0=1$.

We extend the spin-$\tfrac12$ basis to $J=n+\tfrac12$ by contracting each momentum tensor with the spin-$J$ projector on the baryon leg\,\cite{Sanchis-Alepuz:2017jjd}. Writing $I=\{\mu_n\}$ and $H=\{\nu_n\}$, we define the positive-parity covariants
\begin{align}
\nonumber
\mathsf B_{\lambda jr}^{I}
&:=
\big[(\gamma^5)^n\otimes\mathds{1}\big]\,
\mathsf X_{\kappa ij\sigma}\,\mathfrak N_r^{H}
\big[\mathds{1}\otimes\mathds P_n^{HI}\big]
\\
&=\mathsf L_\lambda^{(n)}\otimes\mathsf R_{\kappa jr}^{I}\,,
\label{generalrawbasis}
\end{align}
where the indices in $H$ are contracted and the factor $(\gamma^5)^n$ restores positive parity for odd $n$. With $\lambda=(\kappa,i,\sigma)$, the two Dirac factors read
\begin{align}
\mathsf L_\lambda^{(n)}
&:=(\gamma^5)^{n+\kappa}\mathfrak D_i
   \Lambda_\sigma(P)\gamma^5 C\,,
\label{lbasis}\\
\mathsf R_{\kappa jr}^{I}
&:=(\gamma^5)^\kappa\mathfrak D_j\,
   \mathfrak N_r^{H}\mathds P_n^{HI}\,.
\label{rbasis}
\end{align}
The label $\kappa$ is common to both factors.

In our Euclidean conventions, the positive-energy Rarita--Schwinger projector takes the form\,\cite{Vrancx:2011qv,Sanchis-Alepuz:2017jjd}
\begin{align}
\label{spinprojector}
\mathds P_n^{HI}(P)
=\frac{n+1}{2n+3}\,\Lambda_+(P)\,
 \gamma_\perp^\alpha\gamma_\perp^\beta\,
 \Pi_{n+1}^{\alpha H;\,\beta I}(P)\,,
\end{align}
where $\gamma_\perp^\mu=(\delta^{\mu\nu}-\hat P^\mu\hat P^\nu) \gamma^\nu$ and $\Pi_{n+1}$ projects onto symmetric, traceless tensors of rank $n+1$ transverse to $P$.
For $n=0$, $\mathds P_0=\Lambda_+$ and $\mathsf B_{\lambda j0}=\mathsf X_{\kappa ij\sigma}$, recovering the spin-$\tfrac12$ basis.
A brief discussion of $\mathds P_n^{HI}$ is given in the Supplemental Material, Sec.\,\ref{supsec2}.

With 16 choices for $\lambda$, four for $j$, and $n+1$ for $r$, Eq.\,\eqref{generalrawbasis} yields $64(n+1)$ candidate covariants. For $n\geq1$, these covariants are not orthonormal, but their left factors already satisfy $\tfrac12\mathrm{tr}[\bar{\mathsf L}^{(n)}_\lambda\mathsf L^{(n)}_{\lambda'}]=\delta_{\lambda\lambda'}$ (the bar denotes charge conjugation\,\cite{Note:chargeconjugation}). 
It therefore suffices to orthogonalize the right factors at fixed $\kappa$ using $\mathrm{tr}[\bar U^I V^I]$, where the trace runs over Dirac indices and all Lorentz indices in $I$ are contracted.

At fixed $\kappa$ and $r$, we group the four right factors into two pairs, $(a_1,b_1)=(1,2)$ and $(a_2,b_2)=(3,4)$. For each $\eta=1,2$, we rotate the corresponding pair through $\theta_r=\pi r/2$:
\begin{align}
\label{basisfrakst}
\begin{pmatrix}
\mathfrak S_{\kappa\eta r}^{I}\\[1pt]
\mathfrak T_{\kappa\eta r}^{I}
\end{pmatrix}
:=
\begin{pmatrix}
 \cos\theta_r & \sin\theta_r\\
-\sin\theta_r & \cos\theta_r
\end{pmatrix}
\begin{pmatrix}
\mathsf R_{\kappa a_\eta r}^{I}\\[1pt]
\mathsf R_{\kappa b_\eta r}^{I}
\end{pmatrix}\,.
\end{align}
After this rotation, $\mathrm{tr}[\overline{\mathfrak S}_{\kappa\eta r}^{I}\mathfrak T_{\kappa'\eta' r'}^{I}]=\mathrm{tr}[\overline{\mathfrak T}_{\kappa\eta r}^{I}\mathfrak S_{\kappa'\eta' r'}^{I}]=0$ for all choices of the indices.
The remaining overlaps are diagonal in $\kappa$ and $\eta$, with the same $(n+1)\times(n+1)$ Gram matrix $Z^{(n)}$ in every block:
\begin{align}
\label{trgt}
\begin{aligned}
\mathrm{tr}[\overline{\mathfrak S}_{\kappa\eta r}^I\mathfrak S_{\kappa'\eta'r'}^I]
&=\mathrm{tr}[\overline{\mathfrak T}_{\kappa\eta r}^I\mathfrak T_{\kappa'\eta'r'}^I]\\
&=\,\delta_{\kappa\kappa'}\delta_{\eta\eta'}Z_{rr'}^{(n)}\,.
\end{aligned}
\end{align}
The matrix elements are
\begin{align}
\label{eq:Zrr}
Z_{rr'}^{(n)}
=
\frac{2(n+1)n!}{(2n+1)!!\binom{n}{r'}}
\sum_v
\binom{r}{v}\binom{n-r}{r'-v}\,
\mu_{r+r'-2v}\,,
\end{align}
where the sum runs over $\max(0,r+r'-n)\leq v\leq\min(r,r')$. The weights satisfy $\mu_0=1$ and $\mu_{2a-1}=\mu_{2a}=4^{-a}\binom{2a}{a}$ for $a\geq1$.

Applying the standard Gram--Schmidt orthogonalization\,\cite{Gram1883,Schmidt1907,GolubVanLoan2013} in the order $r=0,\ldots,n$ yields the same triangular transformation in every block:
\begin{align}
\label{basisst}
\begin{pmatrix}
\mathsf S_{\kappa\eta m}^{I}\\[1pt]
\mathsf T_{\kappa\eta m}^{I}
\end{pmatrix}
=
\mathcal A_{nm}\sum_{r=0}^{m}\mathcal C_{mr}
\begin{pmatrix}
\mathfrak S_{\kappa\eta r}^{I}\\[1pt]
\mathfrak T_{\kappa\eta r}^{I}
\end{pmatrix}\,,
\end{align}
where $m=0,\ldots,n$. The normalization factors $\mathcal A_{nm}$ and expansion coefficients
$\mathcal C_{mr}$ are given in closed form by
\begin{align}
\label{normalizationAnm}
\mathcal A_{nm}
&=\sqrt{\frac{(n+1)!(2n+1)!!}
                  {(n+m+1)!(n-m)!}}\,,
\\
\label{coefficientsCmr}
\mathcal C_{mr}
&=(-1)^{\lceil(m-r)/2\rceil}\,
  2^r\binom{\lfloor(m+r)/2\rfloor}{r}\,.
\end{align}
Here $\lceil x\rceil$ and $\lfloor x\rfloor$ denote the ceiling and floor functions, respectively.
The lower triangular matrix $\mathcal C$ has positive diagonal entries $\mathcal C_{mm}=2^m$ and satisfies $(\mathcal C Z^{(n)}\mathcal C^T)_{mm'}=2(n+1)\delta_{mm'}/\mathcal A_{nm}^{\,2}$.
The right factors in Eq.\,\eqref{basisst} are thus orthonormal with respect to the normalized trace $\mathrm{tr}[\bar U^I V^I]/[2(n+1)]$, and the $\mathsf S$ and $\mathsf T$ families remain mutually orthogonal.
A detailed derivation of Eqs.\,\eqref{trgt}--\eqref{coefficientsCmr} will be presented elsewhere.

Combining the orthonormal right factors with the left factors $\mathsf L^{(n)}_{\kappa i\sigma}$ gives $N_{\rm D}^J=64(n+1)$ covariants for spin $J$:
\begin{align}
\label{finalarbitrarybasis}
\mathsf X^{I}_{\kappa i\sigma\eta m\omega}
=
\begin{cases}
\mathsf L^{(n)}_{\kappa i\sigma}
\otimes\mathsf S^{I}_{\kappa\eta m}\,, & \omega=1\,,\\[2pt]
\mathsf L^{(n)}_{\kappa i\sigma}
\otimes\mathsf T^{I}_{\kappa\eta m}\,, & \omega=2\,,
\end{cases}
\end{align}
which satisfy the desired orthonormality relation
\begin{align}
\label{arbitrarybasisorthonormal}
\nonumber
&\frac{1}{4(n+1)}
\mathrm{tr}\big[\bar{\mathsf X}_{\kappa i\sigma\eta m\omega}^{I}\mathsf X_{\kappa' i'\sigma'\eta' m'\omega'}^{I}\big]\\
=&\,\delta_{\kappa\kappa'}\delta_{ii'}\delta_{\sigma\sigma'}\delta_{\eta\eta'}\delta_{mm'}\delta_{\omega\omega'}\,.
\end{align}

Equation\,\eqref{arbitrarybasisorthonormal} establishes linear independence and allows each scalar dressing function in Eq.\,\eqref{diracamp} to be extracted by a single trace with the corresponding dual covariant. For noncollinear relative three-momenta in the baryon rest frame, the three quark Dirac indices and the $2J+1$ positive-energy baryon spin states give $4^3(2J+1)$ components before parity is fixed. Multiplication by $\gamma^5$ on one quark index maps the two parity sectors bijectively onto one another, so each has dimension $4^3(2J+1)/2=64(n+1)$. The covariants in Eq.\,\eqref{finalarbitrarybasis} thus form a complete orthonormal basis for the positive-parity, positive-energy Faddeev amplitude at arbitrary spin $J=n+\tfrac12$.

\medskip

%%%%%%%%%%%%%%%%%%%%%%%%%%%%%%%%%%%%%%%%%%%%%%%%%%%%%%%%%%%%%%%%%%%%%%%%%%%%%%
%%%%%%%%%%%%%%%%%%%%%%%%%%%%%%%%%%%%%%%%%%%%%%%%%%%%%%%%%%%%%%%%%%%%%%%%%%%%%%

\textit{Partial-wave basis for arbitrary spin}---The covariants in Eq.\,\eqref{finalarbitrarybasis} have definite $J^P$ but can mix different values of the total quark spin $s$ and orbital angular momentum $\ell$. We construct a second orthonormal basis for the same space. In this basis, each dressing function multiplies a basis element of definite $(s,\ell)$ in the baryon rest frame.

At fixed momenta, each covariant defines a linear map from the physical baryon spin space $V_B$ to the three-quark Dirac space $V_{qqq}$. Before parity is imposed, the outer products $|\alpha_q,s s_z\rangle\langle JM|$ form a basis for such maps.
Here $|\alpha_q,s s_z\rangle$ denotes a three-quark ket of total spin $s$, and $\langle JM|$ is the bra of a positive-energy baryon state of spin $J$. The spin projections $s_z$ and $M$ refer to a common fixed $z$ axis in the baryon rest frame, and $\alpha_q$ denotes other quantum numbers of the three-quark state. Coupling the three-quark ket to the baryon bra yields the rank-$\mathfrak l$ irreducible spherical tensor operators\,\cite{Blum:2012eca}
\begin{align}
\label{Etensor}
\begin{aligned}
\mathsf E^{\alpha_q}_{s;{\mathfrak l} m}
={}&\sum_{s_z,M}(-1)^{J-M}
    \langle s,s_z;\,J,-M\mid {\mathfrak l},m\rangle
\\
&\quad\times|\alpha_q,s s_z\rangle\langle JM|\,.
\end{aligned}
\end{align}
The phase $(-1)^{J-M}$ and the projection $-M$ account for the dual representation carried by the bra. The allowed ranks are ${\mathfrak l}=|J-s|,\ldots,J+s$, and the Clebsch--Gordan coefficient requires $m=s_z-M$.

The irreducible tensors in Eq.\,\eqref{Etensor} are independent of the relative momenta. To introduce the orbital angular dependence, we rotate these tensors into the frame defined by $\bm p$ and $\bm q$.
For noncollinear momenta, let $R\equiv R(\bm p,\bm q):=(\bm n_3,\bm n_2,-\bm n_1)$ be the rotation matrix, where the $\bm n_i$ are the spatial parts of the vectors in Eq.\,\eqref{orthonormalframe}.
It takes the fixed $z$ axis into the normal $-\bm n_1=\bm n_3\times\bm n_2$ to the momentum plane. With $A=(\alpha_q,s,{\mathfrak l},k)$ and normalization factor $\mathcal N_J$, we define
\begin{align}
\label{partialwavebasis}
\begin{aligned}
\mathscr X_A(\bm p,\bm q)
&=\mathcal N_J\,\mathcal U(R)\,
  \mathsf E^{\alpha_q}_{s;{\mathfrak l} k}\,\mathcal U^\dagger(R)
\\
&=\mathcal N_J\sum_{m=-{\mathfrak l}}^{{\mathfrak l}}
  D^{\mathfrak l}_{mk}(R)\,\mathsf E^{\alpha_q}_{s;{\mathfrak l} m}\,,
\end{aligned}
\end{align}
where ${\mathcal U}=\exp(-i{\bm J}\cdot {\bm \theta})$, with ${\bm J}$ the total angular momentum operator, and ${\bm \theta}$ the rotation-angle vector defined via $R$.
In the Wigner matrix element $D^{\mathfrak l}_{mk}(R)=\langle{\mathfrak l} m|\,\mathcal U(R)|{\mathfrak l} k\rangle$, the indices $m$ and $k$ label the projections with respect to the fixed $z$ axis and the normal $-\bm n_1$ to the momentum plane, respectively; both range from $-\mathfrak l$ to $\mathfrak l$.

In Eq.\,\eqref{partialwavebasis}, the Wigner functions $D^{\mathfrak l}_{mk}(R)$ encode the entire dependence of $\mathscr X_A$ on $\bm p$ and $\bm q$. The orbital angular momentum operator $\bm L=-i(\bm p\times\bm\nabla_{\bm p}+\bm q\times\bm\nabla_{\bm q})$ therefore acts only on these functions, whereas the total quark spin operator $\bm S$ acts only on the three-quark ket. Hence
\begin{align}
\label{xeigenorbital}
\bm S^2\mathscr X_A=s(s+1)\mathscr X_A\,,
\qquad
\bm L^2\mathscr X_A=
\mathfrak l(\mathfrak l+1)\mathscr X_A\,.
\end{align}
Thus, the rank of the momentum-independent spin tensor in Eq.\,\eqref{Etensor} is precisely the total orbital angular momentum quantum number of the three-quark system in the baryon rest frame: $\ell=\mathfrak l$. Henceforth, we use $\ell$ for both.

To express the partial-wave basis in Eq.\,\eqref{partialwavebasis} in components, we first construct the three-quark spin states $|\alpha_q,s s_z\rangle$. In the baryon rest frame, spatial rotations commute with $\gamma^4$, and each of its two eigenspaces carries a spin-$\tfrac12$ representation\,\cite{Basak:2005ir}. We choose an orthonormal Dirac basis of simultaneous eigenstates $\xi_{\rho m}$ of $\gamma^4$ and the single-quark spin operator $S_z^{(q)}$, with eigenvalues $\rho=\pm1$ and $m=\pm\tfrac12$, respectively.
In our representation, $\xi_{+1,1/2}$, $\xi_{+1,-1/2}$, $\xi_{-1,1/2}$, and $\xi_{-1,-1/2}$ are the four columns of the ${4\times 4}$ identity matrix, viz., ${\mathds 1}_{4\times4}=(\xi_{+1,1/2},\xi_{+1,-1/2},\xi_{-1,1/2},\xi_{-1,-1/2})$.

Coupling quarks 1 and 2 to spin $s_{12}$ and subsequently adding the spin of quark 3 yields the three-quark spin wave functions
\begin{align}
\label{quarkf}
\nonumber
\chi_{\bm\rho,s_{12};s s_z;\alpha\beta\gamma}
&=\sum_{m_1,m_2,m_3,m_{12}}
\langle\tfrac12, m_1;\tfrac12, m_2\mid s_{12},m_{12}\rangle
\\
\nonumber
&\times
\langle s_{12},m_{12};\tfrac12, m_3\mid s, s_z\rangle
\\
&\times
(\xi_{\rho_1 m_1})_\alpha
(\xi_{\rho_2 m_2})_\beta
(\xi_{\rho_3 m_3})_\gamma\,,
\end{align}
where $\bm\rho=(\rho_1,\rho_2,\rho_3)$ and $\alpha_q=(\bm\rho,s_{12})$. For each $\bm\rho$, the two couplings $s_{12}=0,1$ yield distinct spin doublets ($s=\tfrac12$), while $s_{12}=1$ also yields a spin quartet ($s=\tfrac32$).

In the baryon rest frame, transversality restricts the Lorentz indices of the Rarita--Schwinger tensor-spinor to spatial values\,\cite{Rarita:1941mf}. Writing $I=(i_1\ldots i_n)$, we couple a spin-$n$ polarization tensor and a Dirac spinor to total spin $J=n+\tfrac12$\,\cite{Auvil:1966eao,Huang:2002ex,Lorce:2009br,Lorce:2009bs}:
\begin{align}
\label{baryonf}
u^I_{JM;\delta}
=\sum_{\lambda,\sigma}
\langle n,\lambda;\tfrac12,\sigma\mid J,M\rangle\,
\epsilon^I_{n\lambda}(\xi_{+1,\sigma})_\delta\,,
\end{align}
where $\lambda=-n,\ldots,n$ and $\sigma=\pm\tfrac12$. The polarization tensors $\epsilon^I_{n\lambda}$ form an orthonormal basis of symmetric traceless spatial tensors of rank $n$, with $\epsilon_{00}=1$. The restriction to $\rho=+1$ selects the positive-energy baryon subspace. In this orthonormal basis, the outer products $|\alpha_q,s s_z\rangle\langle JM|$ have components
\begin{align}
\label{ketbraexplicit}
\big[|\alpha_q,s s_z\rangle\langle JM|\big]^I_
{\alpha\beta\gamma\delta}
=
\chi_{\bm\rho,s_{12};s s_z;\alpha\beta\gamma}
\big(u^I_{JM;\delta}\big)^\ast\,.
\end{align}

Combining Eq.\,\eqref{ketbraexplicit} with Eqs.\,\eqref{Etensor} and \eqref{partialwavebasis} yields the explicit partial-wave basis
\begin{align}
\label{xbasis2}
\mathscr X^I_{\bm\rho,s_{12};s\ell k;\alpha\beta\gamma\delta}
(\bm p,\bm q)
&=\mathcal N_J\sum_{m,s_z,M}
D^\ell_{mk}(R)\,(-1)^{J-M}
\notag\\
&\quad\times\langle s,s_z;\,J,-M\mid\ell,m\rangle
\notag\\
&\quad\times\chi_{\bm\rho,s_{12};s s_z;\alpha\beta\gamma}
\big(u^I_{JM;\delta}\big)^\ast\,.
\end{align}
Both the Clebsch--Gordan transformation and the Wigner rotation are unitary and thus preserve the orthonormality of the outer products. With $\mathcal N_J=2\sqrt{n+1}$ and $A=(\bm\rho,s_{12},s,\ell,k)$, we obtain
\begin{align}
\label{xorthonormal}
\frac{1}{4(n+1)}\operatorname{tr}
\big[(\mathscr X_A^I)^\dagger\mathscr X_B^I\big]
=\delta_{AB}\,,
\end{align}
where all Dirac and spatial indices are contracted.

The parity operator $\widehat{\mathscr P}$ acts on each basis element as $(\widehat{\mathscr P}\mathscr X_A)(\bm p,\bm q)=\Gamma_4\mathscr X_A(-\bm p,-\bm q)$, where $\Gamma_4=\gamma^4\otimes\gamma^4\otimes\gamma^4$; and the eigenvalue of $\widehat{\mathscr P}$ on the Faddeev amplitude $\bm \Psi$ is the baryon parity $\eta_B=\pm1$ (see Sec.\,\ref{supsec3} of the Supplemental Material).
On the other hand, inverting both momenta in the Wigner function gives
\begin{align}
\label{wignerparity}
D^\ell_{mk}\big(R(-\bm p,-\bm q)\big)
= (-1)^k\,D^\ell_{mk}\big(R(\bm p,\bm q)\big)\,.
\end{align}
Since $\Gamma_4\chi=\rho_1\rho_2\rho_3\chi$, Eq.\,\eqref{xbasis2} yields the parity selection rule
\begin{align}
\label{etaBrho}
\eta_B=\rho_1\rho_2\rho_3(-1)^k\,.
\end{align}
At fixed $k$, reversing any one of the three $\rho_i$ interchanges the two parities without changing $(s_{12},s,\ell)$. Thus, opposite parities have identical multiplicities in every $(s,\ell)$ channel.
For either parity, fixing $k$ leaves 4 choices of $\bm\rho$ (see the Supplemental Material, Table\,\ref{tab:rho_k_parity}). Therefore, each allowed triple $(s_{12},s,\ell)\in\{(0,\frac12,\ell),(1,\frac12,\ell),(1,\frac32,\ell)\}$ contributes $4(2\ell+1)$ basis elements.

Using $\sum_{\ell=|J-s|}^{J+s}(2\ell+1)=(2J+1)(2s+1)$, we obtain $4(2J+1)(2+2+4)=64(n+1)$ basis elements. 
This exhausts the dimension of the positive-energy amplitude space at fixed $J^P$ established in the last section.
Together with Eq.\,\eqref{xorthonormal}, this counting establishes completeness.
In the baryon rest frame, the transformation between the two bases follows by projection using either Eq.\,\eqref{arbitrarybasisorthonormal} or Eq.\,\eqref{xorthonormal}.

\begin{table}[t]
\caption{Partial-wave multiplicities for a baryon of spin $J=n+\tfrac12$ ($n\geq1$) and fixed parity. $N_\ell$ denotes the total number of basis elements in each partial wave.}
\label{tab:partial_wave_count}
\centering
\footnotesize
\setlength{\tabcolsep}{3pt}
\renewcommand{\arraystretch}{1.15}
\vspace{4pt}
\begin{tabular*}{\columnwidth}
{@{\extracolsep{\fill}}c|ccc@{\hspace{9pt}}}
\noalign{\hrule height 0.65pt}
\makebox[.11\columnwidth]{$\ell$}
& $s=\tfrac12$ & $s=\tfrac32$ & $N_\ell$ \\[2pt]
\hline
$n-1$ & $0$       & $4(2n-1)$ & $4(2n-1)$  \\
$n$   & $8(2n+1)$ & $4(2n+1)$ & $12(2n+1)$ \\
$n+1$ & $8(2n+3)$ & $4(2n+3)$ & $12(2n+3)$ \\
$n+2$ & $0$       & $4(2n+5)$ & $4(2n+5)$  \\
\hline
Total & $32(n+1)$ & $32(n+1)$ & $64(n+1)$ \\
\noalign{\hrule height 0.65pt}
\end{tabular*}
\end{table}

For $n\geq1$, $(s_{12},s,\ell)=(0,\frac12,\ell)$ and $(1,\frac12,\ell)$, both admit $\ell=n,n+1$, whereas $(s_{12},s,\ell)=(1,\frac32,\ell)$ admits $\ell=n-1,n,n+1,n+2$. As shown in Table\,\ref{tab:partial_wave_count}, the $s=\tfrac12$ and $s=\tfrac32$ sectors have equal dimension, $32(n+1)$, although only the latter contributes to the two extremal partial waves, $\ell=J\pm\tfrac32$.

For $n=0$, the angular-momentum triangle rule restricts $(0,\frac12,\ell)$ and $(1,\frac12,\ell)$ to $\ell=0,1$ and $(1,\frac32,\ell)$ to $\ell=1,2$. We thus recover the known partial-wave multiplicities $(N_0,N_1,N_2)=(8,36,20)$ for the nucleon and, with $n=1$ in Table\,\ref{tab:partial_wave_count}, $(N_0,N_1,N_2,N_3)=(4,36,60,28)$ for the $\Delta(1232)$\,\cite{Eichmann:2016yit}.

Since $s\leq3/2$, $J=5/2$ is the lowest baryon spin for which an $S$ wave is forbidden. Both $N(1675)\,5/2^-$ and $N(1680)\,5/2^+$ admit $(N_1,N_2,N_3,N_4)=(12,60,84,36)$ partial-wave basis elements. An explicit construction of both orthonormal bases for $J^P=5/2^\pm$ is given in Sec.\,\ref{supsec4} of the Supplemental Material.

The preceding construction assumes noncollinear relative three-momenta. For the collinear case, invariance under rotations about their common axis selects the zero-projection component of each irreducible spherical tensor along this axis, as in the meson case (Supplemental Material, Sec.\,\ref{supsec5}).
The angular dependence is then carried by spherical harmonics of degree $\ell$, which acquire a factor $(-1)^\ell$ under spatial inversion.
The parity selection rule thus becomes $\eta_B=\rho_1\rho_2\rho_3(-1)^\ell$.
At fixed $\eta_B$ and $\ell$, four choices of $\bm\rho$ remain, so each allowed triple $(s_{12},s,\ell)$ contributes 4 basis elements.
Each spin doublet admits 2 values of $\ell$, whereas the spin quartet admits 2 for $J=1/2$ and 4 for all $J\geq3/2$.
Consequently, the number of independent covariants for each parity is $4(2+2+2)=24$ for $J=1/2$ and saturates at $4(2+2+4)=32$ for all $J\geq3/2$.

The framework developed herein can, in principle, be extended to bound states with arbitrary quark, antiquark, and gluon content. For the simplest case, $q\bar q$ mesons of arbitrary spin, we present both orthonormal bases and the corresponding parity selection rule in Sec.\,\ref{supsec5} of the Supplemental Material.

\medskip

%%%%%%%%%%%%%%%%%%%%%%%%%%%%%%%%%%%%%%%%%%%%%%%%%%%%%%%%%%%%%%%%%%%%%%%%%%%%%%
%%%%%%%%%%%%%%%%%%%%%%%%%%%%%%%%%%%%%%%%%%%%%%%%%%%%%%%%%%%%%%%%%%%%%%%%%%%%%%

\textit{Summary}---We have constructed two complete orthonormal bases for three-quark Faddeev amplitudes of arbitrary spin $J=n+1/2$. For noncollinear relative three-momenta, a single Gram matrix yields all $64(n+1)$ independent Dirac--Lorentz covariants in closed form.
When the momenta are collinear, the number of independent covariants falls to 24 for $J=1/2$ and saturates at 32 for all $J\geq3/2$.
A complementary construction based on irreducible spherical tensors resolves the amplitudes into rest-frame partial waves of definite total quark spin $s$ and orbital angular momentum $\ell$.

For noncollinear momenta, we obtain the model-independent parity selection rule $\eta_B=\rho_1\rho_2\rho_3(-1)^k$, where $k$ labels the projection of orbital angular momentum along the normal to the momentum plane.
It also implies that, at fixed $J$, opposite parities have identical multiplicities in every $(s,\ell)$ channel, whereas the relative strengths of these partial waves are determined by the dynamics.

The nearly degenerate $N(1675)\,5/2^-$ and $N(1680)\,5/2^+$ provide a particularly revealing example. Both admit $P$, $D$, $F$, and $G$ waves, with the two extremal waves arising exclusively from the quark-spin quartet.
A stringent test of our understanding of baryon structure is whether the same quark-level interaction can account for both the near degeneracy of these states and the $Q^2$ dependence of their electromagnetic transition amplitudes.
More generally, the present framework opens the way to a systematic classification of the spin and orbital structure of multiquark states, hybrid hadrons, and glueballs.

\medskip

%%%%%%%%%%%%%%%%%%%%%%%%%%%%%%%%%%%%%%%%%%%%%%%%%%%%%%%%%%%%%%%%%%%%%%%%%%%%%%

\section*{Acknowledgments}
%\noindent\textbf{Acknowledgments}.
We are grateful for constructive communications with Craig D.~Roberts, Christian S.~Fischer, Gernot Eichmann, Si-xue Qin and Victor I.~Mokeev.
Work supported by: National Natural Science Foundation of China (Grant No. 12647102).
%
%\smallskip

%\bibliographystyle{../../../zProc/z10KITPC/h-physrev4}
%\bibliography{../../../CollectedBiB}

\par
\ifdim\prevdepth>0pt
  \vspace{-\prevdepth}
\fi

\onecolumngrid
\clearpage

%%%%%%%%%%%%%%%%%%%%%%%%%%%%%%%%%%%%%%%%%%%%%%%%%%%%%%%%%%%%%%%%%%%%%%%%%%%%%%
% Supplemental Material: numbering
%%%%%%%%%%%%%%%%%%%%%%%%%%%%%%%%%%%%%%%%%%%%%%%%%%%%%%%%%%%%%%%%%%%%%%%%%%%%%%

\setcounter{page}{1}
\renewcommand{\thepage}{S\arabic{page}}

\setcounter{secnumdepth}{2}

\setcounter{section}{0}
\setcounter{equation}{0}
\setcounter{figure}{0}
\setcounter{table}{0}

\renewcommand{\thesection}{S\arabic{section}}
\renewcommand{\theequation}{S\arabic{equation}}
\renewcommand{\thefigure}{S\arabic{figure}}
\renewcommand{\thetable}{S\arabic{table}}

\providecommand{\theHsection}{}
\renewcommand{\theHsection}{supp.sec.\arabic{section}}
\renewcommand{\theHequation}{supp.eq.\arabic{equation}}
\renewcommand{\theHfigure}{supp.fig.\arabic{figure}}
\renewcommand{\theHtable}{supp.tab.\arabic{table}}

%%%%%%%%%%%%%%%%%%%%%%%%%%%%%%%%%%%%%%%%%%%%%%%%%%%%%%%%%%%%%%%%%%%%%%%%%%%%%%
% Supplemental Material: title
%%%%%%%%%%%%%%%%%%%%%%%%%%%%%%%%%%%%%%%%%%%%%%%%%%%%%%%%%%%%%%%%%%%%%%%%%%%%%%

\begin{center}
{\large\bfseries Supplemental Material\par}
\end{center}

\medskip

%%%%%%%%%%%%%%%%%%%%%%%%%%%%%%%%%%%%%%%%%%%%%%%%%%%%%%%%%%%%%%%%%%%%%%%%%%%%%%
%%%%%%%%%%%%%%%%%%%%%%%%%%%%%%%%%%%%%%%%%%%%%%%%%%%%%%%%%%%%%%%%%%%%%%%%%%%%%%

\section{Faddeev equation}
\label{supsec1}

\begin{figure*}[ht]
\centering
  \includegraphics[width=0.85\textwidth]{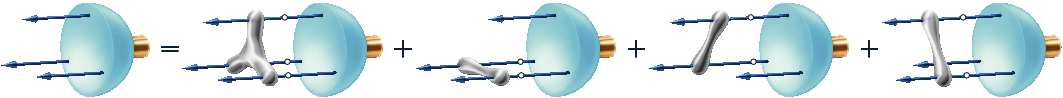}
  \caption{
Poincar\'e-covariant Faddeev equation, Eq.\,\eqref{eq:faddeev}, for the three-quark
amplitude $\bm{\Psi}$.
The \textit{teal hemispheres} represent the amputated Faddeev amplitude $\bm{\Psi}$, while the \textit{thin blue arrows} and \textit{thick gold cylinders} denote the quark and baryon legs, respectively.
Each \textit{open circle} represents a dressed-quark propagator. In the first term on the right-hand side, the \textit{three-armed, Y-shaped silver structure} represents the three-quark irreducible interaction kernel entering $\mathscr K^{\rm 3PI}$.
In each of the remaining three terms, the \textit{two-armed, dumbbell-shaped silver structure} represents the two-quark irreducible interaction kernel entering $\mathscr K_j^{\rm 2PI}$, with quark $j$ acting as the spectator.
}
\label{fig:faddeeveq}
\end{figure*}

In QCD, a baryon bound state of mass $m_B$ appears as a pole in the three-quark scattering matrix at $P^2=-m_B^2$.
Matching the pole residues on both sides of the scattering equation yields the homogeneous Faddeev equation for the bound-state amplitude $\bm{\Psi}$\,\cite{Eichmann:2009qa,Eichmann:2016yit}:
\begin{align}
\label{eq:faddeev}
\bm{\Psi}=\mathscr K^{qqq}\,\bm{\Psi}\,,
\qquad
\mathscr K^{qqq}
=\mathscr K^{\rm 3PI}
 +\sum_{j=1}^{3}\mathscr K^{\rm 2PI}_j\,.
\end{align}
In the notation of Eq.\,\eqref{eq:faddeev}, the operators include the dressed-quark propagators: all three in $\mathscr K^{\rm 3PI}$ and only those of the interacting pair in $\mathscr K^{\rm 2PI}_j$, where $j$ labels the spectator quark (Fig.\,\ref{fig:faddeeveq}).
Momentum integrations and sums over internal indices are implicit.

Even for $\mathscr K^{\rm 3PI}=0$, Eq.\,\eqref{eq:faddeev} retains the full dependence of $\bm{\Psi}$ on both relative momenta. The standard quark--diquark reduction makes a further approximation: it represents the two-quark scattering matrix as a sum of separable terms in selected color-antitriplet diquark channels\,\cite{Cahill:1988dx,Reinhardt:1989rw,Efimov:1990uz,Eichmann:2016yit,Barabanov:2020jvn}.
Comparing the two solutions then reveals which features of $\bm{\Psi}$ the selected diquark channels capture.
The two bases constructed in the main text are independent of both approximations and remain complete for the full three-quark equation.

%%%%%%%%%%%%%%%%%%%%%%%%%%%%%%%%%%%%%%%%%%%%%%%%%%%%%%%%%%%%%%%%%%%%%%%%%%%%%%
%%%%%%%%%%%%%%%%%%%%%%%%%%%%%%%%%%%%%%%%%%%%%%%%%%%%%%%%%%%%%%%%%%%%%%%%%%%%%%

\section{Rarita--Schwinger projector for arbitrary spin}
\label{supsec2}

In the baryon rest frame, a symmetric traceless spatial tensor of rank $n$ carries spin $n$. For $n\geq1$, coupling it to a positive-energy Dirac spinor yields $J=n\pm\tfrac12$.
The Rarita--Schwinger projector selects the $J=n+\tfrac12$ component by removing the $\gamma$ trace.

Let $I=(\mu_1\ldots\mu_n)$ and $H=(\nu_1\ldots\nu_n)$.
With $T^{\mu\nu}=\delta^{\mu\nu}-\hat P^\mu\hat P^\nu$, $\hat P=P/(i m_B)$, and $\gamma_\perp^\mu=T^{\mu\nu}\gamma^\nu$, the positive-energy projector reads\,\cite{Vrancx:2011qv,Sanchis-Alepuz:2017jjd,Eichmann:2016yit}
\begin{align}
\label{eq:supRS}
\mathds P_n^{HI}(P)
=\frac{n+1}{2n+3}\,\Lambda_+(P)\,
 \gamma_\perp^\alpha\gamma_\perp^\beta\,
 \Pi_{n+1}^{\alpha H;\,\beta I}(P)\,,
\end{align}
where $\Lambda_+(P)=(\mathds{1}+\slashed{\hat P})/2$.
The tensor $\Pi_N$, with $N=n+1$, projects onto symmetric traceless tensors of rank $N$ transverse to $P$. For $A=(a_1\ldots a_N)$ and $B=(b_1\ldots b_N)$, its explicit form is\,\cite{Vrancx:2011qv}
\begin{align}
\label{eq:supPi}
\Pi_N^{A;B}(P)
=\sum_{k=0}^{\lfloor N/2\rfloor} c_{Nk}\,
 \mathsf{Sym}_A\mathsf{Sym}_B
 \left[
 \prod_{j=1}^{k}
 T^{a_{2j-1}a_{2j}}T^{b_{2j-1}b_{2j}}
 \prod_{i=2k+1}^{N} T^{a_i b_i}
 \right],
\qquad
c_{Nk}=\frac{(-1)^k N!\,(2N-2k-1)!!}
 {2^k k!\,(N-2k)!\,(2N-1)!!}\,.
\end{align}
Here $\mathsf{Sym}_A$ and $\mathsf{Sym}_B$ independently average over the $N!$ permutations of their respective indices. Empty products equal unity.

%%%%%%%%%%%%%%%%%%%%%%%%%%%%%%%%%%%%%%%%%%%%%%%%%%%%%%%%%%%%%%%%%%%%%%%%%%%%%%
%%%%%%%%%%%%%%%%%%%%%%%%%%%%%%%%%%%%%%%%%%%%%%%%%%%%%%%%%%%%%%%%%%%%%%%%%%%%%%

\section{Parity selection in the partial-wave basis}
\label{supsec3}

To establish the parity transformation of the Faddeev amplitude $\bm{\Psi}$, consider the three-quark wave function of a baryon at rest,
\begin{align}
\label{eq:supParityME}
\Phi_B(x_1,x_2,x_3)
=\langle 0|\mathrm{T}\{q_1(x_1)q_2(x_2)q_3(x_3)\}
 |B,\bm 0;JM\rangle\,,
\end{align}
where $|B,\bm 0;JM\rangle$ denotes a baryon state of spin $J$, spin projection $M$, and parity $\eta_B=\pm1$. Parity leaves $M$ unchanged and acts as $\widehat{\mathscr P}|B,\bm 0;JM\rangle=\eta_B|B,\bm 0;JM\rangle$. 
With positive intrinsic parity assigned to each quark field, $\widehat{\mathscr P}q_i(\bm x,x_4)\widehat{\mathscr P}^{-1}=\gamma^4 q_i(-\bm x,x_4)$. Parity invariance of the vacuum then gives, in momentum space,
\begin{align}
\label{eq:supParityPhi}
(\widehat{\mathscr P}\Phi_B)(\bm p,\bm q)
=\Gamma_4\Phi_B(-\bm p,-\bm q)
=\eta_B\Phi_B(\bm p,\bm q)\,,
\end{align}
with $\Gamma_4=\gamma^4\otimes\gamma^4\otimes\gamma^4$. The dressed-quark propagators satisfy $S_i(-\bm p_i,(p_i)_4)=\gamma^4 S_i(\bm p_i,(p_i)_4)\gamma^4$, so the amputated Faddeev amplitude $\bm{\Psi}$ obeys the same parity transformation law. 

Since $\gamma^4\xi_{\rho m}=\rho\,\xi_{\rho m}$, the three-quark spin states, Eq.\,\eqref{quarkf}, satisfy
\begin{align}
\Gamma_4\chi_{\bm\rho,s_{12};s s_z}
=\rho_1\rho_2\rho_3\,\chi_{\bm\rho,s_{12};s s_z}\,.
\end{align}
Under parity, the basis elements in Eq.\,\eqref{xbasis2} transform as
$(\widehat{\mathscr P}\mathscr X_A)(\bm p,\bm q)
=\Gamma_4\mathscr X_A(-\bm p,-\bm q)$.
Combining this result with Eqs.\,\eqref{xbasis2} and~\eqref{wignerparity} gives $\widehat{\mathscr P}\mathscr X_A =\rho_1\rho_2\rho_3(-1)^k\mathscr X_A$. Comparison with Eq.\,\eqref{eq:supParityPhi} then yields the parity selection rule
\begin{align}
\label{eq:supParityRho}
\eta_B=\rho_1\rho_2\rho_3(-1)^k\,.
\end{align}
At fixed $\eta_B$ and $k$, the four allowed triples $\bm\rho=(\rho_1,\rho_2,\rho_3)$ are listed in Table\,\ref{tab:rho_k_parity}.

\begin{table}[htb]
\caption{Allowed triples $\bm\rho=(\rho_1,\rho_2,\rho_3)$ for each baryon parity $\eta_B$ and even or odd $k$.
At fixed $k$, reversing the baryon parity interchanges the two sets of triples.}
\label{tab:rho_k_parity}
\centering
\renewcommand{\arraystretch}{1.20}
\setlength{\tabcolsep}{9pt}
\vspace{4pt}
\begin{tabular}{cc|cccc}
\noalign{\hrule height 0.65pt}
$k$ for $\eta_B=+1$ & $k$ for $\eta_B=-1$
& \multicolumn{4}{c}{$(\rho_1,\rho_2,\rho_3)$} \\[1pt]
\hline
Even & Odd  & $(+1,+1,+1)$ & $(+1,-1,-1)$
            & $(-1,+1,-1)$ & $(-1,-1,+1)$ \\
Odd  & Even & $(+1,+1,-1)$ & $(+1,-1,+1)$
            & $(-1,+1,+1)$ & $(-1,-1,-1)$ \\
\noalign{\hrule height 0.65pt}
\end{tabular}
\end{table}

%%%%%%%%%%%%%%%%%%%%%%%%%%%%%%%%%%%%%%%%%%%%%%%%%%%%%%%%%%%%%%%%%%%%%%%%%%%%%%
%%%%%%%%%%%%%%%%%%%%%%%%%%%%%%%%%%%%%%%%%%%%%%%%%%%%%%%%%%%%%%%%%%%%%%%%%%%%%%

\section{Explicit construction for spin-\texorpdfstring{$5/2$}{5/2} baryons}
\label{supsec4}

We specialize both constructions to $J^P=5/2^\pm$ for noncollinear relative three-momenta.  Using the frame of Eq.\,\eqref{orthonormalframe}, we obtain 192 basis elements for each parity.

%%%%%%%%%%%%%%%%%%%%%%%%%%%%%%%%%%%%%%%%%%%%%%%%%%%%%%%%%%%%%%%%%%%%%%%%%%%%%%

\subsection{Covariant Dirac basis}

For $n=2$, the three symmetric momentum tensors are
\begin{align}
 \mathfrak N_0^{\mu_1\mu_2}=n_3^{\mu_1} n_3^{\mu_2},\qquad
 \mathfrak N_1^{\mu_1\mu_2}=\tfrac12(n_2^{\mu_1} n_3^{\mu_2}+n_3^{\mu_1} n_2^{\mu_2}),\qquad
 \mathfrak N_2^{\mu_1\mu_2}=n_2^{\mu_1} n_2^{\mu_2} .
 \label{eq:s5N}
\end{align}
Writing $T^{\mu_1\mu_2}=\delta^{\mu_1\mu_2}-\hat P^{\mu_1}\hat P^{\mu_2}$ and $\gamma_\perp^{\mu_1}=T^{\mu_1\mu_2}\gamma^{\mu_2}$, the positive-energy Rarita--Schwinger projector of Sec.\,\ref{supsec2} reduces to
\begin{align}
\begin{aligned}
 \mathds P_2^{\mu_1\mu_2,\nu_1\nu_2}=\Lambda_+(P)\bigg[&
 \tfrac12(T^{\mu_1\nu_1}T^{\mu_2\nu_2}+T^{\mu_1\nu_2}T^{\mu_2\nu_1})-\tfrac15 T^{\mu_1\mu_2}T^{\nu_1\nu_2}\\
 &-\tfrac1{10}\big(
 \gamma_\perp^{\mu_1}\gamma_\perp^{\nu_1} T^{\mu_2\nu_2}
 +\gamma_\perp^{\mu_1}\gamma_\perp^{\nu_2} T^{\mu_2\nu_1}
 +\gamma_\perp^{\mu_2}\gamma_\perp^{\nu_1} T^{\mu_1\nu_2}
 +\gamma_\perp^{\mu_2}\gamma_\perp^{\nu_2} T^{\mu_1\nu_1}\big)\bigg]\,.
\end{aligned}
\label{eq:s5P}
\end{align}
It is symmetric within each index pair, transverse, traceless, and $\gamma$-traceless.  Its trace is $\operatorname{tr}_{\rm D}\mathds P_2^{\mu_1\mu_2,\mu_1\mu_2}=6$.

With $I=(\mu_1\mu_2)$ and $H=(\nu_1\nu_2)$, the unnormalized positive-parity covariants are $\mathsf L^{(2)}_{\kappa i\sigma}\otimes\mathsf R^I_{\kappa jr}$, where
\begin{align}
 \mathsf L^{(2)}_{\kappa i\sigma}
 =(\gamma^5)^\kappa\mathfrak D_i
 \Lambda_\sigma(P)\gamma^5 C,\qquad
 \mathsf R^{I}_{\kappa jr}
 =(\gamma^5)^\kappa\mathfrak D_j\,
 \mathfrak N_r^H\mathds P_2^{HI}.
 \label{eq:s5LR}
\end{align}
Here $\kappa=0,1$, $i,j=1,\ldots,4$, $\sigma=\pm1$, $r=0,1,2$, and $(\mathfrak D_1,\ldots,\mathfrak D_4)=(\mathds{1},\slashed n_2\slashed n_3\slashed n_4,\slashed n_2,\slashed n_3)$. Both factors share the label $\kappa$.

For each $\kappa$, take $(a_\eta,b_\eta)=(1,2)$ for $\eta=1$ and $(3,4)$ for $\eta=2$.  Suppressing $\kappa$ and $I$, we collect the rotated right factors in two columns ordered by $r$,
\begin{align}
 \begin{pmatrix}\mathfrak S_{\eta0}\\\mathfrak S_{\eta1}\\\mathfrak S_{\eta2}\end{pmatrix}
 =\begin{pmatrix}\mathsf R_{a_\eta\,0}\\\mathsf R_{b_\eta\,1}\\-\mathsf R_{a_\eta\,2}\end{pmatrix},
 \qquad
 \begin{pmatrix}\mathfrak T_{\eta0}\\\mathfrak T_{\eta1}\\\mathfrak T_{\eta2}\end{pmatrix}
 =\begin{pmatrix}\mathsf R_{b_\eta\,0}\\-\mathsf R_{a_\eta\,1}\\-\mathsf R_{b_\eta\,2}\end{pmatrix}.
 \label{eq:s5pairs}
\end{align}
Under the trace $\operatorname{tr}_{\rm D}[\bar U^I V^I]$, distinct $(\kappa,\eta)$ sectors are orthogonal, and all mixed $\mathfrak S$--$\mathfrak T$ traces vanish.  For either column, the Gram matrix in $r$ and the factors of the Gram--Schmidt transformation $G^{(2)}=\mathcal A^{(2)}\mathcal C^{(2)}$ are
\begin{align}
 Z^{(2)}=\frac1{5}\begin{pmatrix}4&2&2\\2&3&2\\2&2&4\end{pmatrix},
 \qquad
 \mathcal A^{(2)}=\tfrac12\operatorname{diag}(\sqrt{30},\sqrt{15},\sqrt3),
 \qquad
 \mathcal C^{(2)}=\begin{pmatrix}1&0&0\\-1&2&0\\-1&-2&4\end{pmatrix}.
 \label{eq:s5orth}
\end{align}
Indeed, $\frac16\,G^{(2)} Z^{(2)} (G^{(2)})^{\mathsf T}=\mathds{1}_{3\times3}$. Restoring all indices, we obtain
\begin{align}
 \begin{pmatrix}\mathsf S^I_{\kappa\eta m}\\ \mathsf T^I_{\kappa\eta m}\end{pmatrix}
 =\sum_{r=0}^m G_{mr}^{(2)}
 \begin{pmatrix}\mathfrak S^I_{\kappa\eta r}\\ \mathfrak T^I_{\kappa\eta r}\end{pmatrix},
 \qquad
 \mathsf X^I_{\kappa i\sigma\eta m\omega}
 =\mathsf L^{(2)}_{\kappa i\sigma}\otimes
 \begin{cases}
 \mathsf S^I_{\kappa\eta m},&\omega=1,\\
 \mathsf T^I_{\kappa\eta m},&\omega=2 .
 \end{cases}
 \label{eq:s5X}
\end{align}
For example, the last row of $G^{(2)}$ gives the normalized covariant
\begin{align}
 \mathsf X^I_{(0,1,+1,1,2,1)}
 =-\frac{\sqrt3}{2}\,\Lambda_+(P)\gamma^5 C
 \otimes\left[
 \big(\mathfrak N_0^H
 +2\mathfrak D_2\mathfrak N_1^H
 +4\mathfrak N_2^H\big)\mathds P_2^{HI}
 \right].
 \label{eq:s5covexample}
\end{align}
The 16 choices of $(\kappa,i,\sigma)$ and 12 choices of $(\eta,m,\omega)$, with $m=0,1,2$, give $16\times12=192$ covariants. Writing $A=(\kappa,i,\sigma,\eta,m,\omega)$, we have
\begin{align}
 \mathsf X^I_{A,+}=\mathsf X^I_A,\qquad
 \mathsf X^I_{A,-}=(\gamma^5\otimes\mathds{1})\,\mathsf X^I_A,\qquad
 \frac1{12}\operatorname{tr}\big[\overline{\mathsf X}^I_{A,\eta_B}
                                  \mathsf X^I_{B,\eta_B}\big]=\delta_{AB}.
 \label{eq:s5covnorm}
\end{align}
The bar denotes charge conjugation\,\cite{Note:chargeconjugation}.

%%%%%%%%%%%%%%%%%%%%%%%%%%%%%%%%%%%%%%%%%%%%%%%%%%%%%%%%%%%%%%%%%%%%%%%%%%%%%%

\subsection{Partial-wave basis}

In the baryon rest frame, let $I=(ij)$ and $H=(i'j')$ denote pairs of spatial indices and $R=(\bm n_3,\bm n_2,-\bm n_1)$.
We use the spherical vectors $\bm e_0=\bm e_z$, $\bm e_{\pm1}=\mp(\bm e_x\pm i\bm e_y)/\sqrt2$. The spin-2 polarization tensors $\epsilon^I_{2,\lambda}$ are\,\cite{Sakurai:2011zz}
\begin{align}
 \epsilon^{ij}_{2,\pm2}=e_{\pm1}^i e_{\pm1}^j\,,\qquad
 \epsilon^{ij}_{2,\pm1}=\frac{e_{\pm1}^i e_0^j+e_0^i e_{\pm1}^j}{\sqrt2}\,,
 \qquad
 \epsilon^{ij}_{2,0}=\frac{3e_0^i e_0^j-\delta^{ij}}{\sqrt6}\,.
 \label{eq:s5eps}
\end{align}
Coupling them to a positive-energy spinor gives the six states
\begin{align}
 u^I_{5/2,M}
 =\sqrt{\frac{5/2+M}{5}}\,\epsilon^I_{2,M-1/2}\,\xi_{+1,1/2}
 +\sqrt{\frac{5/2-M}{5}}\,\epsilon^I_{2,M+1/2}\,\xi_{+1,-1/2}\,,
 \qquad M=-\tfrac52,\ldots,\tfrac52\,.
 \label{eq:s5u}
\end{align}
We set $\epsilon^I_{2,\lambda}=0$ for $|\lambda|>2$. The spin sum reproduces Eq.\,\eqref{eq:s5P} in the rest frame, $\sum_M u^I_{5/2,M}(u^H_{5/2,M})^\dagger=\mathds P_2^{IH}$.

Using the three-quark spin wave functions in Eq.\,\eqref{quarkf} and the spin-$5/2$ tensor-spinors constructed above, we obtain the irreducible spherical tensors and the corresponding partial-wave basis:
\begin{gather}
 \left[\mathsf E^{(\bm\rho,s_{12})}_{s;\ell m}\right]
 ^I_{\alpha\beta\gamma\delta}
 =
 \sum_{s_z}(-1)^{5/2-M}
 \langle s,s_z;\tfrac52,-M\mid\ell,m\rangle\,
 \chi_{\bm\rho,s_{12};s s_z;\alpha\beta\gamma}\,
 \bigl(u^I_{5/2,M;\delta}\bigr)^\ast\,,
 \qquad M=s_z-m\,,\quad |M|\leq\tfrac52\,,
 \label{eq:s5E}\\
 \mathscr X^I_{\bm\rho,s_{12};s\ell k;\alpha\beta\gamma\delta}
 (\bm p,\bm q)
 =
 2\sqrt3\sum_{m=-\ell}^{\ell}
 D^\ell_{mk}(R)\,
 \left[\mathsf E^{(\bm\rho,s_{12})}_{s;\ell m}\right]
 ^I_{\alpha\beta\gamma\delta}\,,
 \qquad -\ell\leq k\leq\ell\,.
 \label{eq:s5pw}
\end{gather}
The Clebsch--Gordan transformation and the Wigner rotation are unitary. Hence,
\begin{align}
 \frac{1}{12}\operatorname{tr}\!\left[
 \bigl(\mathscr X^I_{\bm\rho,s_{12};s\ell k}\bigr)^\dagger
 \mathscr X^I_{\bm\rho',s_{12}';s'\ell' k'}
 \right]
 =
 \delta_{\bm\rho\bm\rho'}
 \delta_{s_{12}s_{12}'}
 \delta_{ss'}
 \delta_{\ell\ell'}
 \delta_{kk'}\,,
 \label{eq:s5pworth}
\end{align}
where $\delta_{\bm\rho\bm\rho'}=\prod_{a=1}^3\delta_{\rho_a\rho_a'}$ and all Dirac and spatial indices are contracted.

%%%%%%%%%%%%%%%%%%%%%%%%%%%%%%%%%%%%%%%%%%%%%%%%%%%%%%%%%%%%%%%%%%%%%%%%%%%%%%

\subsection{Parity selection and partial-wave multiplicities}

Since $s\leq 3/2$, $J=5/2$ is the lowest three-quark baryon spin that excludes an $S$ wave.  The two spin doublets, $(s_{12},s,\ell)=(0,\frac12,\ell)$ and $(1,\frac12,\ell)$, admit $\ell=2,3$, whereas the quartet $(1,\frac32,\ell)$ admits $\ell=1,2,3,4$.

For fixed $\eta_B$ and $k$, Eq.\,\eqref{etaBrho} determines $\rho_3=(-1)^k\eta_B\rho_1\rho_2$, leaving four independent choices of $\bm\rho$.
Each allowed $(s_{12},s,\ell)$ channel therefore contributes $4(2\ell+1)$ basis elements for either parity.

As an explicit example, consider the $P$ wave with $(s_{12},s,\ell)=(1,\tfrac32,1)$. Evaluating the Clebsch--Gordan coefficients in Eq.\,\eqref{eq:s5E} yields
\begin{align}
 \left[\mathsf E^{(\bm\rho,1)}_{3/2;1m}\right]
 ^I_{\alpha\beta\gamma\delta}
 &=
 \frac{1}{\sqrt{20}}
 \sum_{s_z=-3/2}^{3/2}
 W_{m s_z}\,
 \chi_{\bm\rho,1;3/2\,s_z;\alpha\beta\gamma}\,
 \bigl(u^I_{5/2,s_z-m;\delta}\bigr)^\ast,
 \qquad
 W=
 \begin{pmatrix}
  1&\sqrt3&\sqrt6&\sqrt{10}\\
  -2&-\sqrt6&-\sqrt6&-2\\
  \sqrt{10}&\sqrt6&\sqrt3&1
 \end{pmatrix},
 \label{eq:s5Pexample}
\end{align}
where the rows of $W$ are ordered by $m=1,0,-1$ and the columns by $s_z=\tfrac32,\tfrac12,-\tfrac12,-\tfrac32$.
For $R=\mathds{1}_{3\times3}$, one has $D^1_{mk}(R)=\delta_{mk}$, so Eq.\,\eqref{eq:s5pw} reduces to
\begin{align}
 \mathscr X^I_{\bm\rho,1;3/2\,1k;\alpha\beta\gamma\delta}
 (\bm p,\bm q)
 =
 2\sqrt3\,
 \left[\mathsf E^{(\bm\rho,1)}_{3/2;1k}\right]
 ^I_{\alpha\beta\gamma\delta},
 \qquad k=0,\pm1.
\end{align}
For any fixed $\bm\rho$, the $k=\pm1$ components have the same parity, opposite to that of the $k=0$ component. For either parity, each of the three values of $k$ admits four distinct triples $\bm\rho$ (cf. Table\,\ref{tab:rho_k_parity}), yielding $3\times4=12$ independent $P$-wave basis elements.

Extending this counting to all allowed channels yields the identical partial-wave multiplicities of $N(1675)\,5/2^-$ and $N(1680)\,5/2^+$ listed in Table\,\ref{tab:s5mult} (cf. Table\,\ref{tab:partial_wave_count}).

\begin{table}[ht]
\caption{Spin-$5/2$ partial-wave multiplicities for either parity.}
\label{tab:s5mult}
\centering
\setlength{\tabcolsep}{13pt}
\renewcommand{\arraystretch}{1.13}
\begin{tabular}{ccccc}
\noalign{\hrule height 0.65pt}
Wave & $(s_{12}=0,s=\tfrac12)$ & $(s_{12}=1,s=\tfrac12)$ & $(s_{12}=1,s=\tfrac32)$ & $N_\ell$\\
\hline
$P$ & 0 & 0 & 12 & 12\\
$D$ & 20 & 20 & 20 & 60\\
$F$ & 28 & 28 & 28 & 84\\
$G$ & 0 & 0 & 36 & 36\\
\hline
Total & 48 & 48 & 96 & 192\\
\noalign{\hrule height 0.65pt}
\end{tabular}
\end{table}

%%%%%%%%%%%%%%%%%%%%%%%%%%%%%%%%%%%%%%%%%%%%%%%%%%%%%%%%%%%%%%%%%%%%%%%%%%%%%%
%%%%%%%%%%%%%%%%%%%%%%%%%%%%%%%%%%%%%%%%%%%%%%%%%%%%%%%%%%%%%%%%%%%%%%%%%%%%%%

\section{Application to mesons of arbitrary spin}
\label{supsec5}

We present the covariant and partial-wave bases for $q\bar q$ mesons of arbitrary spin, and the associated parity selection rule. Detailed derivations and further discussion will be provided elsewhere.

%%%%%%%%%%%%%%%%%%%%%%%%%%%%%%%%%%%%%%%%%%%%%%%%%%%%%%%%%%%%%%%%%%%%%%%%%%%%%%

\subsection{Covariant Dirac basis}

The quark--antiquark Bethe--Salpeter amplitude is the two-body analogue of the three-quark Faddeev amplitude. For a meson of spin $J$, mass $m_M$, and definite parity, its Dirac--momentum part can be expanded in a complete basis of covariants\,\cite{Roberts:1994dr,Roberts:2000aa,Eichmann:2016yit,Fischer:2018sdj,Roberts:2021nhw}:
\begin{align}
\Gamma^I(p,P)
=
\sum_{i=1}^{N_{\rm D}^J}
f_i(p^2,p\cdot P,P^2)\,\tau_i^I(p,P)\,.
\label{eq:meson_amplitude}
\end{align}
Here, $p$ and $P$ are the relative and total momenta, respectively, with $P^2=-m_M^2$ on shell in Euclidean space. The multi-index $I=(\mu_1\ldots\mu_J)$ denotes the $J$ Lorentz indices associated with the meson spin and is absent for $J=0$. 
The covariants $\tau_i^I$ are rank-$J$ Lorentz tensors with values in the space of $4\times4$ Dirac matrices. They are totally symmetric and traceless in their Lorentz indices and transverse to $P$ in each index\,\cite{Fierz:1939zz,Eichmann:2016yit,Krassnigg:2010mh,Hagel:2025ngi}. 
The $f_i$ are scalar dressing functions. For a given parity and flavor structure, the number of independent Dirac--Lorentz covariants is\,\cite{Eichmann:2016yit,Sanchis-Alepuz:2017jjd,Llewellyn-Smith:1969bcu,Krassnigg:2010mh,Fischer:2014xha,Hagel:2025ngi}
\begin{align}
N_{\rm D}^J=
\begin{cases}
4\,, & J=0\,,\\
8\,, & J\geq 1\,.
\end{cases}
\label{eq:meson_dimension}
\end{align}

To construct the basis, we introduce two orthogonal unit vectors,
\begin{align}
\hat{P}^\mu=\frac{P^\mu}{i m_M}\,,\qquad
n^\mu=\frac{p_T^\mu}{\sqrt{p_T^2}}\,,
\label{eq:meson_unit_vectors}
\end{align}
where $p_T^\mu=T^{\mu\nu}p^\nu$ and
\begin{align}
T^{\mu\nu}=\delta^{\mu\nu}-\hat{P}^\mu\hat{P}^\nu
\end{align}
projects onto the three-dimensional subspace transverse to $P$. For $p_T^2\neq 0$, one has $\hat{P}^2=n^2=1$ and $\hat{P}\cdot n=0$.

We then define
\begin{align}
G=\gamma\cdot\hat{P}\,,\qquad
R=\gamma\cdot n\,,\qquad
g^\mu&=(T^{\mu\nu}-n^\mu n^\nu)\gamma^\nu
=\gamma^\mu-\hat{P}^\mu G-n^\mu R\,.
\end{align}
Thus, $g^\mu$ is transverse to both $P$ and $n$. 

Building on earlier covariant decompositions of meson Bethe--Salpeter amplitudes\,\cite{Llewellyn-Smith:1969bcu,Krassnigg:2010mh,Fischer:2014xha,Eichmann:2016yit,Sanchis-Alepuz:2017jjd,Hagel:2025ngi}, we write an orthonormal basis for arbitrary spin $J$ and natural parity $(-1)^J$ in the form
\begin{align}
  \tau_i^I \equiv \tau_{ab\lambda}^I
  = G^a R^b \mathcal{T}_{J\lambda}^I\,,
  \label{mesonbase}
\end{align}
where $a,b,\lambda\in\{0,1\}$, with $\lambda=0$ for $J=0$. The tensors $\mathcal{T}_{J\lambda}^I$ admit the closed form
\begin{align}
  \mathcal{T}_{J\lambda}^{I}
  = \frac{1}{2}\sqrt{\frac{a_J}{L_{J\lambda}}}
  \sum_{r=0}^{\lfloor(J-\lambda)/2\rfloor}
  \frac{(-1)^r(2J-2r-1)!!}
       {2^r r!\,(J-2r-\lambda)!}\,
  \mathsf{Sym}\!\left[g^\lambda T^r n^{J-2r-\lambda}\right]^I\,,
  \label{eq:meson_tensors}
\end{align}
with
\begin{align}
  a_J=\frac{J!}{(2J-1)!!}\,,\qquad
  L_{J0}=1\,,\qquad L_{J1}=J(J+1)\,,\qquad (-1)!!=1\,.
  \label{eq:meson_tensor_norm}
\end{align}
Here $\mathsf{Sym}$ averages over all $J!$ permutations of the free Lorentz indices. The powers of $g$, $T$, and $n$ denote tensor products, with $g^0=\mathds{1}$ in Dirac space. In particular, $\mathcal{T}_{00}=\mathds{1}/2$.

The trace duals of the covariants in Eq.\,\eqref{mesonbase} are
\begin{align}
  (\tau^\vee)^I_{ab\lambda}
  = \mathcal{T}_{J\lambda}^I R^b G^a
  = (-1)^{ab+(a+b)\lambda}\tau^I_{ab\lambda}\,.
  \label{eq:meson_trace_dual}
\end{align}
Contracting all Lorentz indices and taking the Dirac trace gives
\begin{align}
  \operatorname{tr}_{\rm D}\!\left[
    (\tau^\vee)^I_{ab\lambda}\,\tau^I_{a'b'\lambda'}
  \right]
  = \delta_{aa'}\delta_{bb'}\delta_{\lambda\lambda'}\,.
  \label{eq:meson_orthonormality}
\end{align}
Multiplication of each basis element by $\gamma^5$ yields a basis of unnatural parity, $(-1)^{J+1}$.

%%%%%%%%%%%%%%%%%%%%%%%%%%%%%%%%%%%%%%%%%%%%%%%%%%%%%%%%%%%%%%%%%%%%%%%%%%%%%%

\subsection{Partial-wave basis}

In the meson rest frame, each basis element of the Bethe--Salpeter amplitude maps the spin-$J$ polarization space $V_M$ into the quark--antiquark Dirac space $V_{q\bar q}$.
The orthonormal Dirac spinors $\xi_{\rho m}$ used in Eq.\,\eqref{quarkf} satisfy
$\gamma^4\xi_{\rho m}=\rho\,\xi_{\rho m}$ and $S_z^{(q)}\xi_{\rho m}=m\,\xi_{\rho m}$, with $\rho=\pm1$ and $m=\pm\tfrac12$.
In the Condon--Shortley convention, the spin wave functions are
\begin{align}
  \chi_{\rho_1\rho_2;s s_z}
  =\sum_{m_1,m_2}(-1)^{1/2-m_2}
    \bigl\langle
    \tfrac12,m_1;\tfrac12,-m_2\mid s,s_z
    \bigr\rangle\,
    \xi_{\rho_1 m_1}\xi_{\rho_2 m_2}^{\dagger}\,,
  \label{qqbarspin}
\end{align}
where $s=0,1$ and $s_z=m_1-m_2$.

The meson polarization tensors $\epsilon^I_{JM}$, with $I=(i_1\ldots i_J)$ and $M=-J,\ldots,J$, form an orthonormal basis of symmetric traceless spatial tensors of rank $J$.
They satisfy $\sum_I(\epsilon^I_{JM})^*\epsilon^I_{JM'}=\delta_{MM'}$, with $\epsilon_{00}=1$ for $J=0$. Coupling the spin wave functions in Eq.\,\eqref{qqbarspin} to the meson polarization bras yields the irreducible spherical tensors
\begin{align}
  \mathsf E^I_{\rho_1\rho_2;s;\mathfrak l m}
  =\sum_{s_z,M}(-1)^{J-M}
    \langle s,s_z;J,-M\mid\mathfrak l,m\rangle\,
    \chi_{\rho_1\rho_2;s s_z}(\epsilon^I_{JM})^*\,,
  \label{mesonEtensor}
\end{align}
where $|J-s|\leq\mathfrak l\leq J+s$ and $m=s_z-M$. At this stage, $\mathfrak l$ labels the rank of a momentum-independent spin tensor.

In the three-quark construction of Eq.\,\eqref{partialwavebasis}, two noncollinear relative momenta fix a spatial frame.
For a meson, the single relative momentum $\bm p\neq\bm 0$ fixes only one axis, $\bm n=\bm p/|\bm p|$.
If $R_{\bm n}\bm e_z=\bm n$, then $R_{\bm n}R_z(\varphi)$ also takes $\bm e_z$ to $\bm n$ for any $\varphi$. The composition law for Wigner matrices gives
\begin{align}
  D^{\mathfrak l}_{mk}
  \bigl(R_{\bm n}R_z(\varphi)\bigr)
  =\sum_r D^{\mathfrak l}_{mr}(R_{\bm n})
          D^{\mathfrak l}_{rk}\bigl(R_z(\varphi)\bigr)
  =e^{-ik\varphi}D^{\mathfrak l}_{mk}(R_{\bm n})\,.
\end{align}
Independence of the choice of transverse axes therefore selects the $k=0$ column,
\begin{align}
  D^{\mathfrak l}_{m0}(R_{\bm n})
  =\sqrt{\frac{4\pi}{2\mathfrak l+1}}\,
    Y_{\mathfrak l m}^*(\bm n)\,,
\end{align}
where $Y_{\mathfrak l m}(\bm n)=\langle\bm n\mid\mathfrak l,m\rangle$ is the normalized spherical harmonic of degree $\mathfrak l$ and order $m$\,\cite{Sakurai:2011zz}.

Therefore, the meson basis elements are obtained by rotating the zero-projection component of each irreducible spherical tensor in Eq.\,\eqref{mesonEtensor} from the fixed $z$ axis to the direction $\bm n$:
\begin{align}
  \mathscr X^I(\bm n)
  &=
  \left[
  \mathcal U(R_{\bm n})\,
  \mathsf E_{\rho_1\rho_2;s;\mathfrak l 0}\,
  \mathcal U^\dagger(R_{\bm n})
  \right]^I
  \nonumber\\
  &=
  \sum_{m=-\mathfrak l}^{\mathfrak l}
  D^{\mathfrak l}_{m0}(R_{\bm n})\,
  \mathsf E^I_{\rho_1\rho_2;s;\mathfrak l m}\,,
  \label{eq:meson_rotated_tensor}
\end{align}
where ${\mathcal U}=\exp(-i{\bm J}\cdot {\bm \theta}_{\bm n})$, with ${\bm J}$ the total angular momentum operator, and ${\bm \theta}_{\bm n}$ the rotation-angle vector defined via $R_{\bm n}$. All dependence on the momentum direction $\bm n$ is thus carried by the Wigner functions.
The orbital angular momentum operator $\bm L=-i\bm p\times\bm\nabla_{\bm p}$ acts only on $D^{\mathfrak l}_{m0}(R_{\bm n})$, whereas the total quark--antiquark spin acts on $\chi$. Hence
\begin{align}
  \bm S^2\mathscr X^I=s(s+1)\mathscr X^I\,,
  \qquad
  \bm L^2\mathscr X^I
  =\mathfrak l(\mathfrak l+1)\mathscr X^I\,.
\end{align}
Thus the tensor rank $\mathfrak l$ coincides with the orbital angular momentum quantum number $\ell$. With $A=(\rho_1,\rho_2;s,\ell)$, the partial-wave basis reads
\begin{align}
  \begin{aligned}
    \mathscr X^I_{A;\alpha\beta}(\bm n)
    &=\sum_m D^\ell_{m0}(R_{\bm n})
      \bigl[\mathsf E^I_{\rho_1\rho_2;s;\ell m}
      \bigr]_{\alpha\beta}
    \\
    &=\sqrt{\frac{4\pi}{2\ell+1}}\!
      \sum_{m,s_z,M,m_1,m_2}
      Y_{\ell m}^*(\bm n)\,(-1)^{J-M+1/2-m_2}
      \langle s,s_z;J,-M\mid\ell,m\rangle
    \\
    &\quad\times
      \bigl\langle
      \tfrac12,m_1;\tfrac12,-m_2\mid s,s_z
      \bigr\rangle
      (\xi_{\rho_1 m_1})_\alpha
      (\xi_{\rho_2 m_2})_\beta^*
      (\epsilon^I_{JM})^*\,.
  \end{aligned}
  \label{eq:meson_partial_wave_basis}
\end{align}
Since both Clebsch--Gordan transformations are unitary and $\sum_m|D^\ell_{m0}(R_{\bm n})|^2=1$, the basis is orthonormal for each direction $\bm n$,
\begin{align}
  \sum_I\operatorname{tr}_{\mathrm D}\!\left[
    \bigl(\mathscr X_A^I(\bm n)\bigr)^\dagger
    \mathscr X_B^I(\bm n)\right]=\delta_{AB}\,.
  \label{eq:meson_partial_wave_orthogonality}
\end{align}

%%%%%%%%%%%%%%%%%%%%%%%%%%%%%%%%%%%%%%%%%%%%%%%%%%%%%%%%%%%%%%%%%%%%%%%%%%%%%%

\subsection{Parity selection rule}

In the meson rest frame, parity reverses the relative three-momentum $\bm p$ and leaves the relative energy $p_4$ and spin projection $M$ unchanged.
The parity transformations of the quark and antiquark fields imply
\begin{align}
  (\widehat{\mathscr P}\Gamma)^I(p,P)
  =\gamma^4\Gamma^I(p^{\mathscr P},P)\gamma^4
  =\eta_M\,\Gamma^I(p,P)\,,
  \qquad p^{\mathscr P}=(-\bm p,p_4)\,,
  \qquad P=(\bm 0,im_M)\,,
  \label{eq:meson_parity_amplitude}
\end{align}
where $\eta_M=\pm1$ is the meson parity.

Since $\gamma^4\xi_{\rho m}=\rho\,\xi_{\rho m}$, the spin wave functions in Eq.\,\eqref{qqbarspin} satisfy
\begin{align}
  \gamma^4\chi_{\rho_1\rho_2;s s_z}\gamma^4
  =\rho_1\rho_2\,\chi_{\rho_1\rho_2;s s_z}\,.
  \label{eq:meson_spin_parity}
\end{align}
Combining this result with $Y_{\ell m}^*(-\bm n)=(-1)^\ell Y_{\ell m}^*(\bm n)$ in Eq.\,\eqref{eq:meson_partial_wave_basis} yields the parity selection rule
\begin{align}
  \eta_M=\rho_1\rho_2(-1)^\ell\,.
  \label{eq:meson_parity_rule}
\end{align}
The choice $(\rho_1,\rho_2)=(+1,-1)$ thus reproduces the familiar nonrelativistic relation $\eta_M=(-1)^{\ell+1}$.
Each allowed $(s,\ell)$ channel contributes two basis elements for either parity, as shown in Table\,\ref{tab:meson_rho_parity}.
The orbital parity is thus $(-1)^\ell$ for mesons and $(-1)^k$ for baryons with noncollinear relative three-momenta (cf. Eq.\,\eqref{etaBrho}), where $k$ labels the projection with respect to the normal to the momentum plane.

\begin{table}[ht]
  \caption{Allowed pairs $(\rho_1,\rho_2)$ for each meson
  parity $\eta_M$ and orbital angular momentum $\ell$.}
  \label{tab:meson_rho_parity}
  \centering
  \renewcommand{\arraystretch}{1.20}
  \setlength{\tabcolsep}{12pt}
  \vspace{4pt}
  \begin{tabular}{c|cc}
    \noalign{\hrule height 0.65pt}
    $\eta_M$ & Even $\ell$ & Odd $\ell$ \\[1pt]
    \hline
    $+1$ & $(+1,+1),\,(-1,-1)$
         & $(+1,-1),\,(-1,+1)$ \\
    $-1$ & $(+1,-1),\,(-1,+1)$
         & $(+1,+1),\,(-1,-1)$ \\
    \noalign{\hrule height 0.65pt}
  \end{tabular}
\end{table}

For $J=0$, the only allowed channels are $(s,\ell)=(0,0)$ and $(1,1)$, each with two basis elements.
For $J\geq1$, the spin singlet contributes at $\ell=J$ and the spin triplet at $\ell=J-1,J,J+1$.
Both spin sectors contribute at $\ell=J$, giving multiplicities of $2$, $4$, and $2$ for $\ell=J-1$, $J$, and $J+1$, respectively.
Therefore, the partial-wave basis has the same dimension as the covariant Dirac basis,
\begin{align}
  N_{\rm D}^J
  =\begin{cases}
     4\,, & J=0\,,\\
     8\,, & J\geq1\,.
   \end{cases}
  \label{eq:meson_partial_wave_dimension}
\end{align}

%%%%%%%%%%%%%%%%%%%%%%%%%%%%%%%%%%%%%%%%%%%%%%%%%%%%%%%%%%%%%%%%%%%%%%%%%%%%%%
%%%%%%%%%%%%%%%%%%%%%%%%%%%%%%%%%%%%%%%%%%%%%%%%%%%%%%%%%%%%%%%%%%%%%%%%%%%%%%

\end{document}